\documentclass[letterpaper]{article} 
\usepackage[preprint]{aaai2027}  
\usepackage[hyphens]{url}  
\usepackage{graphicx} 
\usepackage{natbib}  
\usepackage{caption} 
\usepackage{algorithm}
\usepackage{algorithmic}

\usepackage{booktabs}

\usepackage{complexity}
\newclass{\XNLP}{XNLP}
\usepackage{amsthm, amsmath, amssymb}
\usepackage{makecell}
\usepackage{tikz}
\usepackage[font=normalsize]{subfig}

\newtheorem{theorem}{Theorem}

\newtheorem{claim}{Claim}
\usepackage{cleveref}
\usepackage{thm-restate}

\newcommand{\defproblem}[3]{
\noindent
\fbox{
  \begin{minipage}{0.94\columnwidth}
  \begin{tabular*}{0.93\columnwidth}{@{\extracolsep{\fill}}lr} #1 \end{tabular*} \\
  {\textbf{Input:}} #2  \\
  {\textbf{Question:}} #3
  \end{minipage}
  }
}

\newcommand{\prob}{\textsc{EIVD}}

\title{Eliminating Majority Illusion via Vertex Deletion: Algorithms \& Complexity 
}
 
\author{
        Foivos Fioravantes\textsuperscript{\rm 1,\rm 2}\equalcontrib,
    Fionn {Mc~Inerney}\textsuperscript{\rm 3}\equalcontrib
}
\affiliations{
    \textsuperscript{\rm 1}UVSQ, DAVID, GS Computer Science Paris-Saclay University, Versailles, F-78035, France\\
    \textsuperscript{\rm 2}Dept.~of Theoretical Computer Science, Faculty of Information Technology, Czech Technical University, Prague, Czechia\\
    \textsuperscript{\rm 3}Telef\'{o}nica Scientific Research, Barcelona, Spain\\
    foivos.fioravantes@uvsq.fr, fionn.mcinerney@telefonica.com
}

\begin{document}

\maketitle

\begin{abstract}
Majority illusion is a phenomenon in social networks concerning the consensus on the popularity of conflicting opinions. Given two opposing opinions, one held by the majority of the network's agents, and the other by the minority, an agent is under illusion if the majority of its neighbors believe in the minority opinion. This is undesirable, as the agent may form an erroneous picture of the prevalence of these opinions in the network. As such, multiple works have considered the optimization problem of minimally modifying the network so that no agent is under illusion. We continue this line of work, exploring the modification operation of isolating agents from the rest of the network, i.e., deleting the corresponding vertices. 

We provide a systematic algorithmic study of this problem. We first show that it is \NP-hard and inapproximable. Despite this, we design a linear-time algorithm for trees. We then consider the more refined parameterized complexity paradigm. We prove that the problem is at least \W[2]-hard parameterized by the solution size, diameter, maximum degree or even the pathwidth of the input graph, with the latter ruling out extending the positive result for trees to ``tree-like'' graphs. However, we prove that it is fixed-parameter tractable (\FPT) parameterized by the neighborhood diversity, a parameter that generalizes the well-established vertex cover number.
\end{abstract}


\section{Introduction}

In this work, we focus on the \textit{majority illusion} paradox initially introduced in~\cite{LYW16}. Consider two mutually exclusive opinions that have spread in a social network, e.g., Linux is better than Windows versus Windows is better than Linux. Clearly, there is one opinion that is more popular than the other. However, if we were to ask a computer science student which opinion they believe to be the more popular, we may receive the wrong answer. In other words, the opinions of an individual's immediate peers may distort the individual's perception of a global preference; this is exactly the phenomenon that interests us.

Apart from introducing the concept of majority illusion, the authors of~\cite{LYW16} also verified its presence in synthetic and real-world networks, and proposed characteristics of networks that make the phenomenon more prevalent. One can then ask which structures are less prone to exhibiting illusions. Formally, given a network, can one decide if there is an assignment of opinions to the agents of the network so that at least a certain proportion of the agents are \textit{under illusion} (i.e., report the wrong majority)? The authors of~\cite{GKLRT25} showed that this is a computationally hard problem, but provide efficient algorithms for networks with specific structures. This problem was further considered in~\cite{SS26}, where the authors paint a fuller picture of its parameterized  complexity. The links between the structure of the network and the presence of agents under illusion were further studied in~\cite{VCG25}, where the authors considered a plethora of different families of graphs (modeling social networks) and showed that, in most cases, it is possible for the majority of the agents to be under illusion. 

The above works focus on the identification of characteristics of networks where illusions may occur. But there is also a \textit{dynamic} aspect to the phenomenon of majority illusion, as it can be used to model the spread of false information. For example, agents that are under illusion may adopt the unpopular opinion, progressively shifting the balance and, in some cases, leading to the whole network adopting that opinion (see~\cite{BE17} and~\cite{CLGT20} for studies on similar models). This dynamism is based on the well-documented observation that the higher the proportion of an individual's peers that hold an opinion, the higher the chance that this individual will also adopt this opinion~\cite{D74,FJ11}. Indeed, in~\cite{LYW16}, the authors mention ``social contagion'': an opinion adopted by a group of agents can spread in the whole network via peer influence. This can have dire consequences on the network, as it can, e.g., influence political decision making~\cite{R15,AFV23} or elections~\cite{WV18,WEKV22}. Moreover, the same models can be used to simulate the spread of disease rather than opinion~\cite{A94,BCKC06}. Deciding which initial nodes suffice to be infected so that eventually the infection spreads to the whole network is mainly referred to as \textit{target set selection}~\cite{DR01}; see~\cite{P02} for a survey and~\cite{DKT22} for a parameterized complexity analysis of the topic. Similar considerations also appear under the name \textit{bootstrap percolation}, introduced in~\cite{J79}; see~\cite{DNR23} and~\cite{BBLN24} for recent works. If illusions can lead to such cascades, then a network where many agents are under illusion is inherently vulnerable.

It then becomes clear that having agents under illusion in a network is undesirable. But how could one proceed to eliminate these illusions? One approach to achieve this, initially proposed in~\cite{FLLSS25} and revisited in~\cite{JR27} for directed graphs, is to influence some agents so that they change their opinion. Considering this influencing as a costly procedure, we would then want to identify the smallest set of agents whose change of opinion would completely eliminate the illusions from the network. 

A different approach, suggested in~\cite{GKLRT25}, revolves around three operations to partially eliminate illusions: solely adding edges, solely removing edges, or both adding and removing edges to and from the network so that at least a fraction of the agents are not under illusion. These operations can be placed in the broader literature on operations on edges of networks to induce desirable effects~\cite{CTF18,ZZLZC19,CFGL21}. Once more, it was shown that solving the corresponding optimization problems is computationally hard. However, it was surprisingly proven that these optimization problems become solvable in polynomial time if we want to completely eliminate illusions from the network~\cite{DTN0V25}. 

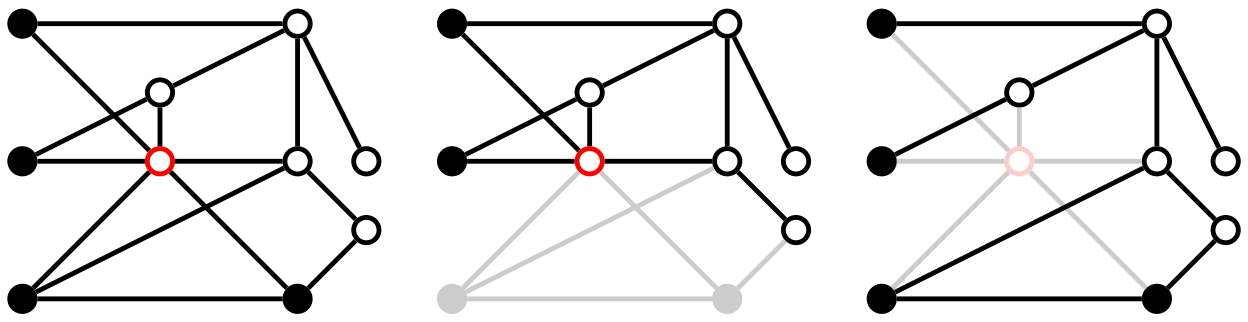
\begin{figure}[!t]
    \centering
    \scalebox{0.91}{
        \subfloat[$G$]{
        \begin{tikzpicture}[inner sep=0.65mm]    
            \node[draw, circle, line width=1pt, fill = black] (u1) at (0,0) []{};
            \node[draw, circle, line width=1pt] (u2) at (1,1.5) []{};
            \node[draw, circle, line width=1pt, fill = black] (u3) at (0,2) []{};
            \node[draw, circle, line width=1pt, color = red] (u4) at (1,1) []{};
            \node[draw, circle, line width=1pt, fill = black] (u5) at (2,0) []{};
            \node[draw, circle, line width=1pt] (u6) at (2,1) []{};
            \node[draw, circle, line width=1pt, fill = black] (u7) at (0,1) []{};
            \node[draw, circle, line width=1pt] (u8) at (2.5,0.5) []{};
            \node[draw, circle, line width=1pt] (u9) at (2.5,1) []{};
            \node[draw, circle, line width=1pt] (u10) at (2,2) []{};
            \phantom{\node[draw, circle, line width=1pt] (phantom) at (1.25,-0.28) []{};}

            \phantom{\node[draw, circle, line width=1pt] (phantom) at (1.25,2.15) []{};}

            \draw[-, line width=1pt, color=black]  (u1) -- (u4);
            \draw[-, line width=1pt, color=black]  (u1) -- (u6);
            \draw[-, line width=1pt, color=black]  (u1) -- (u5);
            \draw[-, line width=1pt, color=black]  (u2) -- (u4);
            \draw[-, line width=1pt, color=black]  (u2) -- (u7);
            \draw[-, line width=1pt, color=black]  (u2) -- (u10);
            \draw[-, line width=1pt, color=black]  (u3) -- (u4);
            \draw[-, line width=1pt, color=black]  (u3) -- (u10);
            \draw[-, line width=1pt, color=black]  (u4) -- (u5);
            \draw[-, line width=1pt, color=black]  (u4) -- (u6);
            \draw[-, line width=1pt, color=black]  (u4) -- (u7);
            \draw[-, line width=1pt, color=black]  (u6) -- (u8);
            \draw[-, line width=1pt, color=black]  (u6) -- (u10);
            \draw[-, line width=1pt, color=black]  (u9) -- (u10);
            \draw[-, line width=1pt, color=black]  (u5) -- (u8);
        \end{tikzpicture}
        }\hspace{4pt}
        \subfloat[$G_1$]{
        \begin{tikzpicture}[inner sep=0.65mm]    
            \node[draw, circle, line width=1pt, fill = black!20, color = black!20] (u1) at (0,0) []{};
            \node[draw, circle, line width=1pt] (u2) at (1,1.5) []{};
            \node[draw, circle, line width=1pt, fill = black] (u3) at (0,2) []{};
            \node[draw, circle, line width=1pt, color = red] (u4) at (1,1) []{};
            \node[draw, circle, line width=1pt, fill = black!20, color = black!20] (u5) at (2,0) []{};
            \node[draw, circle, line width=1pt] (u6) at (2,1) []{};
            \node[draw, circle, line width=1pt, fill = black] (u7) at (0,1) []{};
            \node[draw, circle, line width=1pt] (u8) at (2.5,0.5) []{};
            \node[draw, circle, line width=1pt] (u9) at (2.5,1) []{};
            \node[draw, circle, line width=1pt] (u10) at (2,2) []{};
            \phantom{\node[draw, circle, line width=1pt] (phantom) at (1.25,-0.28) []{};}
            \phantom{\node[draw, circle, line width=1pt] (phantom) at (1.25,2.15) []{};}

            \draw[-, line width=1pt, color=black, fill = black!20, color = black!20]  (u1) -- (u4);
            \draw[-, line width=1pt, color=black, fill = black!20, color = black!20]  (u1) -- (u6);
            \draw[-, line width=1pt, color=black, fill = black!20, color = black!20]  (u1) -- (u5);
            \draw[-, line width=1pt, color=black]  (u2) -- (u4);
            \draw[-, line width=1pt, color=black]  (u2) -- (u7);
            \draw[-, line width=1pt, color=black]  (u2) -- (u10);
            \draw[-, line width=1pt, color=black]  (u3) -- (u4);
            \draw[-, line width=1pt, color=black]  (u3) -- (u10);
            \draw[-, line width=1pt, color=black, fill = black!20, color = black!20]  (u4) -- (u5);
            \draw[-, line width=1pt, color=black]  (u4) -- (u6);
            \draw[-, line width=1pt, color=black]  (u4) -- (u7);
            \draw[-, line width=1pt, color=black]  (u6) -- (u8);
            \draw[-, line width=1pt, color=black]  (u6) -- (u10);
            \draw[-, line width=1pt, color=black]  (u9) -- (u10);
            \draw[-, line width=1pt, color=black, fill = black!20, color = black!20]  (u5) -- (u8);
        \end{tikzpicture}
        }\hspace{4pt}
        \subfloat[$G_2$]{
        \begin{tikzpicture}[inner sep=0.65mm]    
            \node[draw, circle, line width=1pt, fill = black] (u1) at (0,0) []{};
            \node[draw, circle, line width=1pt] (u2) at (1,1.5) []{};
            \node[draw, circle, line width=1pt, fill = black] (u3) at (0,2) []{};
            \node[draw, circle, line width=1pt, color = red!20] (u4) at (1,1) []{};
            \node[draw, circle, line width=1pt, fill = black] (u5) at (2,0) []{};
            \node[draw, circle, line width=1pt] (u6) at (2,1) []{};
            \node[draw, circle, line width=1pt, fill = black] (u7) at (0,1) []{};
            \node[draw, circle, line width=1pt] (u8) at (2.5,0.5) []{};
            \node[draw, circle, line width=1pt] (u9) at (2.5,1) []{};
            \node[draw, circle, line width=1pt] (u10) at (2,2) []{};
            \phantom{\node[draw, circle, line width=1pt] (phantom) at (1.25,-0.28) []{};}
            \phantom{\node[draw, circle, line width=1pt] (phantom) at (1.25,2.15) []{};}

            \draw[-, line width=1pt, color=black, fill = black!20, color = black!20]  (u1) -- (u4);
            \draw[-, line width=1pt, color=black]  (u1) -- (u5);
            \draw[-, line width=1pt, color=black, fill = black!20, color = black!20]  (u2) -- (u4);
            \draw[-, line width=1pt, color=black]  (u2) -- (u10);
            \draw[-, line width=1pt, color=black, fill = black!20, color = black!20]  (u3) -- (u4);
            \draw[-, line width=1pt, color=black]  (u3) -- (u10);
            \draw[-, line width=1pt, color=black, fill = black!20, color = black!20]  (u4) -- (u5);
            \draw[-, line width=1pt, color=black, fill = black!20, color = black!20]  (u4) -- (u6);
            \draw[-, line width=1pt, color=black, fill = black!20, color = black!20]  (u4) -- (u7);
            \draw[-, line width=1pt, color=black]  (u6) -- (u8);
            \draw[-, line width=1pt, color=black]  (u6) -- (u10);
            \draw[-, line width=1pt, color=black]  (u9) -- (u10);
            \draw[-, line width=1pt, color=black]  (u1) -- (u6);
            \draw[-, line width=1pt, color=black]  (u2) -- (u7);
            \draw[-, line width=1pt, color=black]  (u5) -- (u8);
        \end{tikzpicture}
        }
    }
    \caption{Example of majority illusion and its elimination via vertex deletion. The white (black, resp.) vertices have label~$0$ ($1$, resp.). The white vertices are the majority. The white vertex highlighted in red is under illusion in $G$ as only two of its six neighbors are white. To fix this, one could, e.g., delete at least two of its black neighbors (graph $G_1$), or delete it (graph $G_2$). The second solution is better, as it is of smaller size. This is potentially counter-intuitive: to remove illusions, it may be optimal to delete vertices with the majority label.}\label{fig:example}
\end{figure}

In this work, we propose a different operation to eliminate illusions, motivated by the desire to measure how robust a network is against an unpopular idea or contagious disease. Specifically, we seek the smallest set of vertices whose deletion (along with their incident edges) results in a graph where no vertex is under illusion. We call this the \textsc{Eliminating Illusion via Vertex Deletion} (\prob) problem. See~\Cref{fig:example} for an example and the ``Preliminaries'' section for a formal definition. Our approach is similar to the edge removal operation proposed in~\cite{GKLRT25}, but instead of deleting individual edges, we remove all edges incident to the identified vertices, thereby isolating certain agents. Moreover, it is a reasonable relaxation of the approach introduced in~\cite{FLLSS25}, as agents can be impeded from influencing their neighbors in ours, while in theirs, the opinions of agents can be changed, after which they influence their neighbors with the opposite opinion. Natural applications of our model could be, e.g., isolating or quarantining agents to limit the spread of disease or misinformation.

\paragraph{Our contributions.} We begin by exhibiting the computational hardness of \prob. In particular, we show that \prob\ is \NP-hard, even when restricted to planar graphs of maximum degree~$3$ (\Cref{thm:planar}). We then establish that \prob\ is highly inapproximable and rule out a Fixed Parameter Tractable (\FPT) algorithm for it parameterized by the solution size~$k$ under standard complexity assumptions, even when restricted to graphs of diameter~$2$ (\Cref{thm:dom-set}). We thus turn our attention to identifying restrictions on the input that lead to efficient algorithms. In particular, as one of our main contributions, we design a linear-time algorithm for \prob\ on trees~(\Cref{thm:trees}). This is achieved through a dynamic programming approach that requires an intricate analysis. 

In search of more general positive results, we employ the \textit{parameterized complexity} paradigm. Unfortunately, our previous hardness results imply that the existence of an \FPT~algorithm is highly unlikely when parameterizing by the solution size, the maximum degree or the diameter of the input graph. Nevertheless, we provide an \FPT~algorithm for \prob\ with respect to the combined parameter solution size plus maximum degree of the input graph (\Cref{thm:k-plus-delta}). The next natural way to proceed is to leverage our linear-time algorithm for trees, and generalize it to ``tree-like'' graphs. Specifically, we seek an \FPT\ algorithm for \prob\ parameterized by the treewidth of the input graph, one of the most famous structural parameters that has also been considered for many other problems in AI~\cite{ScanagattaCCZ16,BrandGR23,FGMT25}. It turns out that this is also very unlikely to exist, as we prove that \prob\ is \XNLP-hard parameterized by even the pathwidth of the input graph~(\Cref{thm:pathwidth}). We close with a final positive result, an \FPT~algorithm for \prob\ parameterized by the neighborhood diversity~\cite{La12,GKLRT25} of the input graph~(\Cref{thm:FPT-nd}), a parameter that generalizes the well-studied vertex cover number~\cite{BlazejGKPSS23,ChalopinCMR24,BKM26}. 

\section{Preliminaries}

For each positive integer $x$, set $[x]:=\{1,\dots,x\}$. Let $G$~be~an undirected simple graph. The open neighborhood of a vertex $v\in V(G)$ in $G$ is denoted by $N_G(v):=\{u: uv\in E(G)\}$. The degree of a vertex $v\in V(G)$ in $G$ is denoted by $d_G(v):=|N_G(v)|$. When the context is clear, the subscript~$G$ is omitted in each of these notations. We say that $v\in V(G)$ is a \emph{universal} vertex of~$G$ if $N(v)=V(G)\setminus \{v\}$. The maximum degree of $G$ is denoted by $\Delta(G):=\max_{v\in V(G)}{d(v)}$. Subdividing an edge $uv\in E(G)$ means to remove the edge~$uv$ from $G$, add a vertex $w$ to $G$, and add the edges $uw$ and $vw$ to $G$. Given a subset $S\subseteq V(G)$ of vertices of $G$, we denote by $G[S]$ the subgraph of~$G$ induced by the vertices of~$S$, and by $G-S$ the induced subgraph of~$G$ obtained by deleting the vertices in~$S$ along with their incident edges. 

Let $f:V(G)\rightarrow \{0,1\}$ be a labeling of the vertices of $G$. Given a subset $S\subseteq V(G)$, we say that \emph{$f$ restricted to $G-S$} is the labeling $f':V(G-S)\rightarrow \{0,1\}$, where $f'(v)=f(v)$ for all $v\in V(G-S)$. Without loss of generality, we assume that there are more vertices with label $0$ than label~$1$ in~$G$, i.e., label $0$ is the majority label. Let $d_G^1(v):=|\{u\in N_G(v): f(u)=1\}|$ and $d_G^0(v):=|\{u\in N_G(v): f(u)=0\}|$. We say that $v\in V(G)$ \textit{is under illusion} in $G$ if there are more vertices in its open neighborhood with label $1$ than those with label $0$, i.e., $d_G^1(v)>d_G^0(v)$. Importantly, although the majority label may change after the vertices in $S\subseteq V(G)$ are removed, we still consider label~$0$ to be the majority label as it was the initial one. This way our model also correctly covers the case where the vertices in $S$ are instead isolated (all incident edges removed). Lastly, we say that a labeling 
$f$ induces no illusion in $G$ if no vertex is under illusion in~$G$. In this paper, we study the following decision problem:

\medskip 

\defproblem{\textsc{Eliminating Illusion via Vertex Deletion} (\prob)}{A graph $G$, a labeling $f:V(G)\rightarrow \{0,1\}$, and an integer $k\geq 1$.}{Is there a subset $S\subseteq V(G)$ such that $|S|\leq k$ and $f$ restricted to $G-S$ induces no illusion in $G-S$?}

\medskip

As is standard in complexity-theoretic works, we consider the decision problem rather than its optimization variant. However, two of our algorithms (\Cref{thm:trees} and \Cref{thm:FPT-nd}) actually solve the corresponding optimization problem, and all of our hardness results of course apply to both~variants.

\paragraph*{Parameterized Complexity.}
In the parameterized complexity paradigm, the runtime of algorithms are measured not only with respect to the input size~$n$ of the problem, but also a \emph{parameter} $k\in \mathbb{N}$ that typically captures well-defined structural properties of the input. A parameterized problem is considered efficiently solvable if it can be solved in $f(k) \cdot n^{O(1)}$ time for some computable function $f$; we then call it \emph{Fixed-Parameter Tractable} (\FPT) parameterized by $k$. The main idea is to obtain polynomial-time algorithms for \NP-hard problems when the parameter is bounded.

To rule out a parameterized problem being \FPT\ parameterized by $k$, one typically proves that the problem is $\W[t]$-hard for some integer $t \geq 1$ via a parameterized reduction. A problem that is \XNLP-hard~\cite{BGNS24} is $\W[t]$-hard for all $t \geq 1$.
For more on parameterized complexity, see, e.g.,~\cite{DowneyF13,CyganFKLMPPS15}.

\paragraph*{Pathwidth and Treewidth.}

A \emph{path decomposition} $\mathcal{P} = (P,\{B_p\}_{p \in V(P)})$ of $G$ is a path $P$, such that

\begin{itemize}
    \item every node $p \in V(P)$ has an associated bag $B_p \subseteq V(G)$ such that the union of all the bags is equal to $V(G)$;
    \item for each edge $uv \in E(G)$, there is at least one bag $B_p$ with $u, v \in B_p$;
    \item for each vertex $v \in V(G)$, the nodes whose bags contain $v$ induce a connected subgraph of $P$.
\end{itemize} 

The \emph{width} of a path decomposition is $\max\{|B_p|: p \in V(P)\} -1$. The \emph{pathwidth} of $G$ is the smallest value~$k$ such that there exists a path decomposition of $G$ of width $k$. The \emph{treewidth} of $G$ is analogously defined, except that $P$ is not restricted to being a path, but rather a tree. 

\section{\prob\ is Hard and Inapproximable}

We first prove that \prob\ is \NP-hard, even when restricted to planar graphs of maximum degree~$3$. To do so, we reduce from the \textsc{Vertex Cover} problem, in which we are given a graph $G$ and an integer $k\geq 0$, and the question is whether there exists $S\subseteq V(G)$ such that $|S|\leq k$ and $G-S$ is edgeless. Specifically, we reduce from the \textsc{Vertex Cover} problem restricted to planar graphs of maximum degree~$3$, which is known to be \NP-hard~\cite{GareyJ77}. 

\begin{theorem}\label{thm:planar}
    \prob~is \NP-hard, even when restricted to planar graphs of maximum degree $3$.
\end{theorem}

\begin{proof}
    Given an instance $(G,k)$ of \textsc{Vertex Cover} in which $G$ is planar and has maximum degree~$3$, we construct an instance $(G',f,k)$ of \prob\ as follows. We give label $1$ to the original vertices of $G$, and we add $|V(G)|+1$ isolated vertices with label $0$ in order for $0$ to be the majority label in~$G'$. Clearly, $G'$ is constructed in polynomial time, and is planar and has maximum degree~$3$.

    For the forward direction, let $S\subseteq V(G)$ be a vertex cover of $G$ of size at most $k$. Then, $G'-S$ is edgeless, and hence, $f$ restricted to $G'-S$ induces no illusion in $G'-S$. For the reverse direction, let $S\subseteq V(G')$ be such that $|S|\leq k$ and $f$ restricted to $G'-S$ induces no illusion in $G'-S$. If $G'-S$ contains an edge, then that edge must be in $G$, and thus, both endpoints of that edge would be under illusion in $G'-S$ as every vertex originally in $G$ has label~$1$. Thus, $G'-S$ must be edgeless, and hence, $S$ must contain a vertex cover of $G$. 
\end{proof}

Given that \prob\ is \NP-hard, even in restricted cases, one could hope that it can be approximated in polynomial time or is \FPT\ by the natural parameter: the solution size $k$. We rule out both of these cases under standard complexity assumptions, even when \prob\ is restricted to graphs of diameter~$2$. We do so via a reduction from the \textsc{Dominating Set} problem, in which we are given a graph $G$ and an integer $k\geq 1$, and the question is whether there exists $S\subseteq V(G)$ such that $|S|\leq k$ and, for all $v\in V(G)\setminus S$, there exists $u\in S$ such that $uv\in E(G)$. The \textsc{Dominating Set} problem is known to be \W[2]-hard parameterized by the solution size~\cite{DowneyF95}, and cannot be approximated in polynomial time to within a factor of $c\log(n)$ for any constant $c<1$ unless $\P=\NP$~\cite{DS14}, where $n$ is the number of vertices in the input graph.

\begin{theorem}\label{thm:dom-set}
    Even when restricted to $n$-node graphs of diameter~$2$, \prob\ is \W[2]-hard parameterized by the solution~size $k$, and cannot be approximated in polynomial time to within a factor of $c\log{n}$ for any constant $c<1/2$, unless $\P=\NP$.
\end{theorem}

\begin{proof}
    Let $(G,k)$ be an instance of \textsc{Dominating Set}. Without loss of generality, assume that $G$ has minimum degree~$2$. We construct an instance $(G',f,k)$ of \prob\ as follows. We give label $1$ to the original vertices of $G$, and, for all $v\in V(G)$, we attach $d_G(v)-2$ pendent vertices with label~$0$ to $v$. Lastly, we add a universal vertex with label~$0$, and attach $|V(G)|$ pendent vertices with label~$0$ to it. See~\Cref{fig:reduction} for an illustrative example. Thus, $G'$ is constructed in polynomial time, has diameter~$2$, and $|V(G')|=O(|V(G)|^2)$. 

\begin{figure}[!t]
    \centering
    \scalebox{0.6}{
        \begin{tikzpicture}[inner sep=1mm]    
        \begin{scope}[xshift=-2cm,yshift=4.6cm]
            \node[draw, circle, line width=1pt, fill = black] (V1) at (0,0) []{};
            \node[draw, circle, line width=1pt, fill = black] (V2) at (2,0) []{};
            \node[draw, circle, line width=1pt, fill = black] (V3) at (2,2) []{};
            \node[draw, circle, line width=1pt, fill = black] (V4) at (0,2) []{};
            \node[draw, circle, line width=1pt, fill = black] (V5) at (3,1) []{};

            \draw[-, line width=1pt, color=black] (V1) -- (V2);
            \draw[-, line width=1pt, color=black] (V2) -- (V3);
            \draw[-, line width=1pt, color=black] (V3) -- (V4);
            \draw[-, line width=1pt, color=black] (V4) -- (V1);
            \draw[-, line width=1pt, color=black] (V1) -- (V3);
            \draw[-, line width=1pt, color=black] (V2) -- (V4);
            \draw[-, line width=1pt, color=black] (V5) -- (V2);
            \draw[-, line width=1pt, color=black] (V5) -- (V3);

            \node at (1.5,-1) []{{\LARGE(a) $G$}};
        \end{scope}
          
        \node[draw, circle, line width=1pt, fill = black] (v1) at (0,0) []{};
        \node[draw, circle, line width=1pt, fill = black] (v2) at (2,0) []{};
        \node[draw, circle, line width=1pt, fill = black] (v3) at (2,2) []{};
        \node[draw, circle, line width=1pt, fill = black] (v4) at (0,2) []{};
        \node[draw, circle, line width=1pt, fill = black] (v5) at (3,1) []{};
        \node[draw, circle, line width=1pt] (w1) at (-1,0) []{};       
        \node[draw, circle, line width=1pt] (w2) at (-1,2) []{};       
        \node[draw, circle, line width=1pt] (w3) at (2,-1.2) []{};       
        \node[draw, circle, line width=1pt] (w4) at (3.2,-0.7) []{};   
        \node[draw, circle, line width=1pt] (w5) at (3.5,2.2) []{};    
        \node[draw, circle, line width=1pt] (w6) at (2,3) []{};        
    
        \node[draw, circle, line width=1pt] (z) at (-3,1) [label={[xshift=0.1mm, yshift=-1.5mm]below:{\scalebox{1.5}{$w$}}}]{};
        \node[draw, circle, line width=1pt] (z1) at (-4,1.5) []{};
        \node[draw, circle, line width=1pt] (z2) at (-4,0.5) []{};
        \node[draw, circle, line width=1pt] (z3) at (-3.5,2) []{};
        \node[draw, circle, line width=1pt] (z4) at (-3.5,0) []{};
        \node[draw, circle, line width=1pt] (z5) at (-4.5,1) []{};
    
        \draw[-, line width=1pt, color=black] (v1) -- (v2);
        \draw[-, line width=1pt, color=black] (v2) -- (v3);
        \draw[-, line width=1pt, color=black] (v3) -- (v4);
        \draw[-, line width=1pt, color=black] (v4) -- (v1);
        \draw[-, line width=1pt, color=black] (v1) -- (v3);
        \draw[-, line width=1pt, color=black] (v2) -- (v4);
        \draw[-, line width=1pt, color=black] (v5) -- (v2);
        \draw[-, line width=1pt, color=black] (v5) -- (v3);
        \draw[-, line width=1pt, color=black] (w1) -- (v1);
        \draw[-, line width=1pt, color=black] (w2) -- (v4);
        \draw[-, line width=1pt, color=black] (w3) -- (v2);
        \draw[-, line width=1pt, color=black] (w4) -- (v2);
        \draw[-, line width=1pt, color=black] (w5) -- (v3);
        \draw[-, line width=1pt, color=black] (w6) -- (v3);
    
        \draw[-, line width=1pt, color=black] (z) -- (z1);
        \draw[-, line width=1pt, color=black] (z) -- (z2);
        \draw[-, line width=1pt, color=black] (z) -- (z3);
        \draw[-, line width=1pt, color=black] (z) -- (z4);
        \draw[-, line width=1pt, color=black] (z) -- (z5);
    
        \draw[-, line width=1pt, color=black] (z) -- ++(0.8,-0.8);
        \draw[-, line width=1pt, color=black] (z) -- ++(0.8,-0.5);
        \draw[-, line width=1pt, color=black] (z) -- ++(0.8,-0.2);
        \draw[-, line width=1pt, color=black] (z) -- ++(0.8,0.1);
        \draw[-, line width=1pt, color=black] (z) -- ++(0.8,0.4);
        \draw[-, line width=1pt, color=black] (z) -- ++(0.8,0.7);
        \draw[-, line width=1pt, color=black] (z) -- ++(0.8,1.0);
        \draw[-, line width=1pt, color=black] (z) -- ++(0.8,1.2);
        \draw[-, line width=1pt, color=black] (z) -- ++(0.8,-1.1);
        \draw[-, line width=1pt, color=black] (z) -- ++(0.8,-1.3);
        \draw[-, line width=1pt, color=black] (z) -- ++(0.8,1.4);

        \node at (-0.5,-1.9) []{{\LARGE (b) $G'$}};
        \end{tikzpicture}
        }
    \caption{Example of the construction in the proof of~\Cref{thm:dom-set}. The black vertices have label~$1$ and the white ones have label~$0$. The vertex $w$ in $G'$ is a universal vertex.}\label{fig:reduction}
\end{figure}
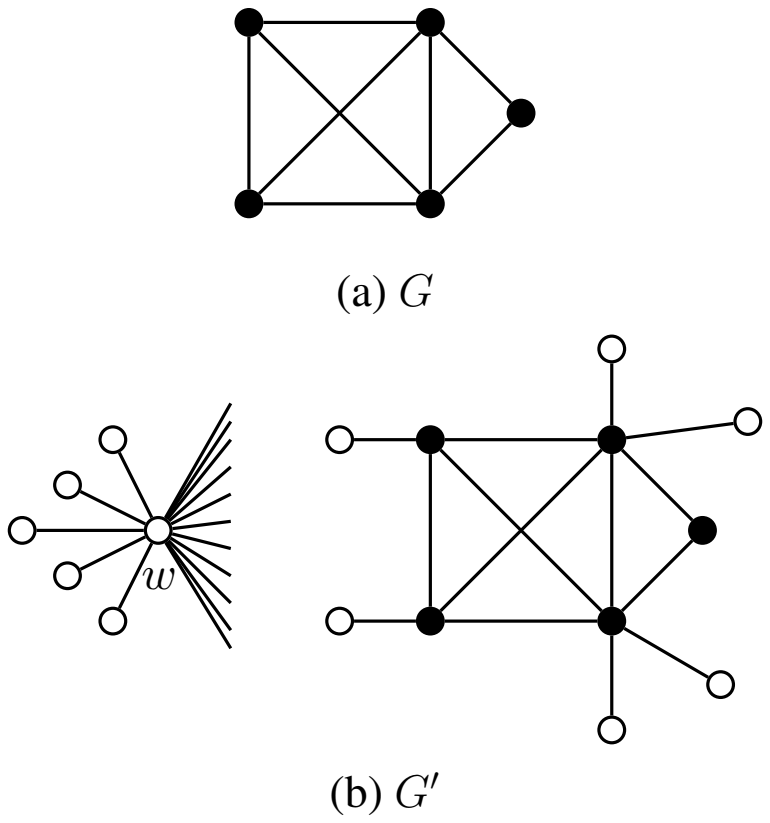

    For the forward direction, let $S\subseteq V(G)$ be a dominating set of $G$ of size at most $k$. By definition, every vertex in $G$ is either in $S$ or adjacent to a vertex in $S$, and $S$ consists only of vertices with label~$1$ according to $f$ in $G'$. Hence, since the only vertices in $G'$ that are under illusion are those that are originally in $G$, if we delete the vertices of $S$ from~$G'$, we get that every vertex in $G'$ that was under illusion is either deleted or at least one of its neighbors with label~$1$ is deleted. Thus, since for all $v\in V(G)$, we have that $d_G^1(v)-d_G^0(v)=1$, then $f$ restricted to $G'-S$ induces no illusion in $G'-S$.
    
    For the reverse direction, let $S\subseteq V(G')$ be such that $|S|\leq k$ and $f$ restricted to $G'-S$ induces no illusion in $G'-S$. Since each of the vertices originally from $G$ are under illusion in $G'$ and these are the only vertices with label~$1$ in~$G'$, then each of these vertices must either be in~$S$ or have at least one of its neighbors in $S$. Thus, $S$ must contain a dominating set of $G$.
\end{proof}

\section{The Case of Trees}
Due to the intractibility established in the previous section, we turn our attention to more restricted graph classes. In particular, as \prob\ is already \NP-hard in planar graphs (\Cref{thm:planar}), we study the case of trees as they are a subclass of planar graphs. Despite the previous hardness results, we manage to design a linear-time algorithm for \prob\ in trees through a highly non-trivial dynamic programming approach.

\begin{theorem}\label{thm:trees}
\prob~is solvable in linear time on trees. 
\end{theorem}

\begin{proof}
Let $(T,f,k)$ be the considered instance of \prob, and root $T$ in an arbitrary vertex $r\in V(T)$. Our dynamic programming algorithm recursively computes three parameters: $A(T_u)$, $B(T_u)$, and $C(T_u)$, for all $u\in V(T)$ (except for $C(T_r)$), where $T_u$ is the subtree rooted at $u$. These three parameters are defined as follows (see also Figure~\ref{fig:trees}): 
\begin{itemize}
    \item $A(T_u)$ is the minimum size of $S\subseteq V(T_u)$ such that $f$ restricted to $T_u-S$ induces no illusion in $T_u-S$.
    \item $B(T_u)$ is the minimum size of $S\subseteq V(T_u)\setminus \{u\}$ such that $f$ restricted to $(T_u-u)-S$ induces no illusion in $(T_u-u)-S$.
    \item $C(T_u)$ is the minimum size of $S\subseteq V(T_u)\setminus \{u\}$ such that $f$ restricted to $(T_u+w)-S$ induces no illusion in $(T_u+w)-S$ except for possibly $w$ (i.e., $w$ may be under illusion), where $w$ is a pendent leaf attached to~$u$. As $C(T_r)$ is not computed, $w$ is always a vertex in $T$ (the parent of $u$). If $w$ and each child of $u$ has label~$1$, then no solution~$S$ exists here, in which case we set $C(T_u)=\infty$.
\end{itemize}

\begin{figure}
    \centering
    \includegraphics[width=0.455\columnwidth]{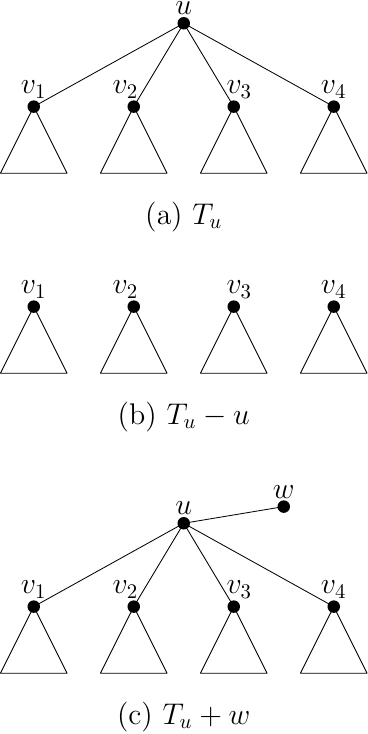}
    \caption{Given a subtree $T_u$, (a), (b), and (c) display the respective considered graphs for computing $A(T_u)$, $B(T_u)$, and $C(T_u)$ in the proof of Theorem~\ref{thm:trees}.}
    \label{fig:trees}
\end{figure}

The aim of our dynamic programming algorithm is to compute $A(T_r)$. We now describe how to recursively compute the three parameters for a given subtree~$T_u$ where $v_1,\dots,v_{\ell}$ are the children of $u$. Intuitively, to compute $A(T_u)$, one needs to decide whether to delete $u$. If $u$ is deleted, then $B(T_u)$ is needed, and otherwise, the $B(T_{v_i})$'s and $C(T_{v_i})$'s are needed. When considering $C(T_{v_i})$, we let $w=u$. We begin with an easy claim and then show how to compute~$B(T_u)$.

\begin{claim}\label{clm:bounds2}
    For all $i\in [\ell]$, if $v_i$ has label~$1$, then $C(T_{v_i})\geq B(T_{v_i})$.
\end{claim}

\begin{proof}
     If $C(T_{v_i})=\infty$, then $C(T_{v_i})\geq B(T_{v_i})$. Otherwise, let $S\subseteq V(T_{v_i})\setminus \{v_i\}$ be an optimal solution corresponding to $C(T_{v_i})$. As $v_i$ has label~$1$, then $S$ is also a solution corresponding to $B(T_{v_i})$. Hence, $B(T_{v_i})\leq C(T_{v_i})$.
\end{proof}

\begin{claim}\label{clm:B}
    $B(T_u)=\sum_{i=1}^{\ell}A(T_{v_i})$.
\end{claim}

\begin{proof}
Since the components of $T_u-u$ are $T_{v_1},\dots,T_{v_{\ell}}$, the equation holds by the definitions of $A(T_{v_i})$ and~$B(T_u)$.
\end{proof}

We now provide the procedure to compute $A(T_u)$ and prove its correctness later on. If there exists an optimal solution~$S$ corresponding to $A(T_u)$ such that $u\in S$, then $A(T_u)=B(T_u)+1$ and $S$ consists of $u$ and an optimal solution corresponding to $B(T_u)$. Otherwise, set $A(T_u)=0$ and $S=\emptyset$, and proceed as follows. 

\begin{enumerate}
    \item For all $i\in [\ell]$ such that $C(T_{v_i})\geq B(T_{v_i})+2$, add $v_i$ and the optimal solution corresponding to $B(T_{v_i})$ to $S$, and increase $A(T_u)$ by $B(T_{v_i})+1$.
    \item For all $i\in [\ell]$ such that $v_i$ has label~$1$ and  $C(T_{v_i})=B(T_{v_i})+1$, add $v_i$ and the optimal solution corresponding to $B(T_{v_i})$ to $S$, and increase $A(T_u)$ by $B(T_{v_i})+1$.
    \item For the remaining $i\in [\ell]$ such that $v_i$ has label~$1$ and $v_i$ is not in $S$, we have that $C(T_{v_i})=B(T_{v_i})$ (by~Claim~\ref{clm:bounds2}). Let $T':=T_u-S$. If $d_{T'}^1(u)>d_{T'}^0(u)$, then for $d_{T'}^1(u)-d_{T'}^0(u)$ remaining $v_i$'s with label~$1$, add~$v_i$ and the optimal solution corresponding to $B(T_{v_i})$ to $S$, and increase $A(T_u)$ by $B(T_{v_i})+1$.
    \item For the remaining $i\in [\ell]$ such that $v_i$ is not in $S$, add the optimal solution corresponding to $C(T_{v_i})$ to $S$, and increase $A(T_u)$ by $C(T_{v_i})$.
\end{enumerate}

The value of $A(T_u)$ is then the minimum of $B(T_u)+1$ and the final value obtained through the four steps above.

\begin{claim}\label{clm:A}
    The above procedure correctly computes $A(T_u)$.
\end{claim}

\begin{proof}
     First, suppose that $u$ is not in any optimal solution. We prove the optimality of each of the four steps:
    \begin{enumerate}
        \item If $v_i$ is not added to $S$, then we need to add $C(T_{v_i})\geq B(T_{v_i})+2$ vertices to $S$ for $T_{v_i}$, while if $v_i$ is added to $S$, then we only need to add $B(T_{v_i})+1$ vertices to $S$ for~$T_{v_i}$. Thus, although $v_i$ may have label~$0$, we have added at least one less vertex to $S$, and so, we can add a neighbor of $u$ with label~$1$ to $S$ to negate the cost of losing a neighbor of $u$ with label~$0$. Hence, this step is optimal. 
        \item Whether or not $v_i$ is added to $S$, we need to add $C(T_{v_i})=B(T_{v_i})+1$ vertices to $S$ for $T_{v_i}$. As $v_i$ has label~$1$ and is adjacent to $u$, it is better to have $v_i$ in $S$, and hence, this step is optimal.
        \item By Claim~\ref{clm:bounds2}, $C(T_{v_i})=B(T_{v_i})$ for any remaining $v_i$ with label~$1$ that is not in $S$. To ensure that $u$ is not under illusion in $G-S$, if $d_{T'}^1(u)>d_{T'}^0(u)$ for $T'=T_u-S$, then $d_{T'}^1(u)-d_{T'}^0(u)$ more $v_i$'s with label~$1$ must be added to $S$. As $C(T_{v_i})=B(T_{v_i})$ for the remaining $v_i$'s with label~$1$ not in $S$, it does not matter which of the $d_{T'}^1(u)-d_{T'}^0(u)$ $v_i$'s with label $1$ we add to $S$. For each of these $v_i$'s we add to $S$, we also need to add $B(T_{v_i})$ vertices to $S$. Hence, this step is optimal.

        \item For any remaining~$v_i$, by the past steps, $C(T_{v_i})=B(T_{v_i})$ if $v_i$ has label~$1$, and $C(T_{v_i})\leq B(T_{v_i})+1$ if $v_i$ has label~$0$. Since an additional $B(T_{v_i})$ vertices need to be added to $S$ for any such $v_i$ that is added to $S$, it is optimal to instead add the optimal solution corresponding to $C(T_{v_i})$ to $S$. Note that $u$ is unaffected by this step since a solution corresponding to $C(T_{v_i})$ cannot contain $v_i$ by definition.
        \end{enumerate}
        By the definitions of the parameters and step 3.~(for $u$), after the procedure is finished, $f$ restricted to $T_u-S$ induces no illusion in $T_u-S$. As each of the above steps is optimal, they correctly compute $A(T_u)$ if $u$ is not in any optimal solution. If there exists an optimal solution $S$ corresponding to $A(T_u)$ such that $u\in S$, then $A(T_u)=B(T_u)+1$ by the definition of $B(T_u)$. Hence, the value of $A(T_u)$ is the minimum of $B(T_u)+1$ and the value obtained assuming $u$ is not in any optimal solution (i.e., through the four steps).
\end{proof}

To compute $C(T_u)$, we follow the same four steps as for $A(T_u)$ when $u$ is not in any optimal solution (by definition, $u$ cannot be in any solution for $C(T_u)$), with only a slight modification for step 3. Specifically, for each step, we replace $A(T_u)$ by $C(T_u)$, and for step~3., we change the definition of $T'$ to $T':=(T_u-S)+w$, where $w$ is the parent of $u$~in~$T$ ($w$ always exists since $C(T_r)$ is not computed). A proof analogous to the one of Claim~\ref{clm:A} then proves that $C(T_u)$ is correctly computed.

Now that we have shown how to recursively compute the three parameters $A(T_u)$, $B(T_u)$, and $C(T_u)$, we describe how the dynamic programming works from the leaves of the tree up to the root $r$. It first computes the values of these three parameters for each leaf $u$, and they are all $0$ except for $C(T_u)$ which is either $0$ or $\infty$ depending on the label of its parent $w$. It then computes $B(T_w)$ for each parent $w$ of a leaf, followed by $A(T_w)$ and $C(T_w)$, and continues like this until it reaches the root. As mentioned before, $A(T_r)$ is the minimum size of $S\subseteq V(T)$ such that $f$ restricted to $T-S$ induces no illusion in $T-S$, i.e., it is the optimal solution to the considered instance $(T,f,k)$ of \prob.

Finally, we establish the runtime of our algorithm. The three parameters can be computed for the leaves of $T$ in time linear in the number of leaves. For all $u\in V(T)$ such that $T_u$ is a subtree of $T$ where $v_1,\dots,v_{\ell}$ are the children of~$u$, each of the parameters (excluding $C(T_r)$) can be computed in time linear in~$\ell$ by dynamically storing each of the subtrees (as they are computed) in one of four groups matching the conditions of the four steps, i.e., according to the label of its root, its $C(T_{v_i})$, and its $B(T_{v_i})$, so that the steps to compute $A(T_u)$ and $C(T_u)$ can be executed without further sorting. Hence, $A(T_r)$ can be computed in linear time.
\end{proof}

\section{The Parameterized Complexity of \prob}

In this section, we focus on finding \FPT\ algorithms for \prob. Although Theorems~\ref{thm:planar} and \ref{thm:dom-set} rule out \FPT\ algorithms for \prob\ parameterized by the solution size $k$, the maximum degree or the diameter of the input graph, we find tractability when combining the former two parameters.

\begin{theorem}\label{thm:k-plus-delta}
    \prob\ is \FPT\ parameterized by $k+\Delta(G)$.
\end{theorem}
\begin{proof}
    If $f$ induces no illusion in $G$, then we are done. Otherwise, let $v\in V(G)$ be under illusion in $G$. There are at most $2^{d(v)}$ ways to ensure that $v$ is no longer under illusion: either delete $v$ or a non-empty subset of $N(v)$. 
    
    We describe a branching algorithm. Initially, set $S=\emptyset$. Starting from the root and then for each branch, first the algorithm checks whether $f$ restricted to $G-S$ induces an illusion in $G-S$. If it does not, then it returns that it is a YES-instance. Otherwise, if $k\leq 0$, it discards that branch (note that $k\geq 1$ at the root), and if $k>0$, it selects any vertex that is under illusion in $G-S$. The algorithm now branches on the at most $2^{\Delta(G)}$ ways of adding vertices to~$S$ to ensure that the currently selected vertex is not under illusion in $G-S$. For each of these possibilities, it also reduces~$k$ (for that branch) by the number of vertices added to $S$ (for that branch), and if the new value for $k$ is less than $0$, then it discards that branch. Either the algorithm eventually returns that it is a YES-instance or all remaining branches are discarded, in which case it returns that it is a NO-instance.

    Since it is a brute-force branching algorithm, the order the vertices under illusion are considered in is irrelevant, and the correctness of the algorithm immediately follows. For each branching step, at most $2^{\Delta(G)}$ branches are generated and the value of $k$ is reduced by at least one in each branch. Hence, the algorithm runs in $2^{O(\Delta(G)\cdot k)}\cdot |V(G)|^{O(1)}$ time. 
\end{proof}

We then concentrate on structural parameters of the input graph, with the aim of extending our positive result for trees to graphs of bounded treewidth. However, we prove that this is not possible under standard complexity assumptions, i.e., we show that \prob\ is \XNLP-hard parameterized by even the pathwidth of the input graph. We prove this result via a reduction from the \textsc{Minimum Maximum Outdegree (MMO)} problem. In this problem, we are given a graph $G$, an edge weighting $w:E(G)\rightarrow \mathbb{Z}^+$, and $R\in \mathbb{Z}^+$. Both $w$ and $R$ are encoded in unary. The question is whether there exists an orientation of the edges in $G$, resulting in an oriented graph $D$, such that, for all $v\in V(D)$, the weighted outdegree of $v$ in $D$ is at most~$R$. For all $v\in V(G)$, let $wd_G(v)$ be the weighted degree of $v$ in $G$. For all $v\in D$, let $wd_D^+(v)$ ($wd_D^-(v)$, resp.) be the weighted outdegree (indegree, resp.) of $v$ in~$D$. Observe that, for all $v\in V(D)$, $wd_D^+(v)\leq R$ if and only if $wd_D^-(v)\geq wd_G(v)-R$. It is known that \textsc{MMO} is \XNLP-hard parameterized by the pathwidth of the input graph~\cite{BodlaenderCW22}. Our reduction is heavily-inspired by the one in~\cite{FLLSS25} that proves the same result for a variant of \prob.

\begin{theorem}\label{thm:pathwidth}
    \prob\ is \XNLP-hard, parameterized by the pathwidth of the input graph.
\end{theorem}

\begin{proof}

\begin{figure}
\centering
    \scalebox{0.63}{
        \begin{tikzpicture}[inner sep=1.1mm]    
            \node[draw, circle, line width=1pt, fill = black] (u1) at (0,3) [label={[xshift=0mm,yshift=0mm]above: {\scalebox{1.5}{$u_1$}}}]{};
            \node[draw, circle, line width=1pt, fill = white] (u2) at (1,3) []{};
            \node[draw, circle, line width=1pt, color = black!30, fill = black!30] (u3) at (2,3) []{};
            \node[draw, circle, line width=1pt, fill = white] (u4) at (3,3) []{};
            \node[draw, circle, line width=1pt, fill = black] (u5) at (4,3) [label={[xshift=2mm,yshift=0mm]above left: {\scalebox{1.5}{$u_3$}}}]{};
            \node[draw, circle, line width=1pt, fill = white] (u6) at (5,3) []{};
            \node[draw, circle, line width=1pt, color = black!30, fill = black!30] (u7) at (6,3) []{};
            \node[draw, circle, line width=1pt, fill = white] (u8) at (7,3) []{};
            \node[draw, circle, line width=1pt, fill = black] (u9) at (8,3) [label={[xshift=0mm,yshift=0mm]above: {\scalebox{1.5}{$u_5$}}}]{};
            \node[draw, circle, line width=1pt, fill = white] (u10) at (9,3) []{};
            \node[draw, circle, line width=1pt, color = black!30, fill = black!30] (u11) at (10,3) []{};

            \node[draw, circle, line width=1pt, fill = white] (w1) at (0,2) []{};
            \node[draw, circle, line width=1pt, fill = white] (w3) at (2,2) []{};
            \node[draw, circle, line width=1pt, fill = white] (w5) at (4,2) []{};
            \node[draw, circle, line width=1pt, fill = white] (w7) at (6,2) []{};
            \node[draw, circle, line width=1pt, fill = white] (w9) at (8,2) []{};
            \node[draw, circle, line width=1pt, fill = white] (w11) at (10,2) []{};
        
            \node[draw, circle, line width=1pt, color = black!30, fill = black!30] (v1) at (0,1) [label={[xshift=0mm,yshift=0mm]below: {\scalebox{1.5}{$v_1$}}}]{};
            \node[draw, circle, line width=1pt, fill = white] (v2) at (1,1) []{};
            \node[draw, circle, line width=1pt, fill = black] (v3) at (2,1) []{};
            \node[draw, circle, line width=1pt, fill = white] (v4) at (3,1) []{};
            \node[draw, circle, line width=1pt, color = black!30, fill = black!30] (v5) at (4,1) [label={[xshift=2mm,yshift=0mm]below left: {\scalebox{1.5}{$v_3$}}}]{};
            \node[draw, circle, line width=1pt, fill = white] (v6) at (5,1) []{};
            \node[draw, circle, line width=1pt, fill = black] (v7) at (6,1) []{};
            \node[draw, circle, line width=1pt, fill = white] (v8) at (7,1) []{};
            \node[draw, circle, line width=1pt, color = black!30, fill = black!30] (v9) at (8,1) [label={[xshift=0mm,yshift=0mm]below: {\scalebox{1.5}{$v_5$}}}]{};
            \node[draw, circle, line width=1pt, fill = white] (v10) at (9,1) []{};
            \node[draw, circle, line width=1pt, fill = black] (v11) at (10,1) []{};

            \draw[-, line width=1pt]  (u1) -- (u2);
            \draw[-, line width=1pt]  (u2) -- (u3);
            \draw[-, line width=1pt]  (u3) -- (u4);
            \draw[-, line width=1pt]  (u4) -- (u5);
            \draw[-, line width=1pt]  (u5) -- (u6);
            \draw[-, line width=1pt]  (u6) -- (u7);
            \draw[-, line width=1pt]  (u7) -- (u8);
            \draw[-, line width=1pt]  (u8) -- (u9);
            \draw[-, line width=1pt]  (u9) -- (u10);
            \draw[-, line width=1pt]  (u10) -- (u11);

            \draw[-, line width=1pt]  (v1) -- (v2);
            \draw[-, line width=1pt]  (v2) -- (v3);
            \draw[-, line width=1pt]  (v3) -- (v4);
            \draw[-, line width=1pt]  (v4) -- (v5);
            \draw[-, line width=1pt]  (v5) -- (v6);
            \draw[-, line width=1pt]  (v6) -- (v7);
            \draw[-, line width=1pt]  (v7) -- (v8);
            \draw[-, line width=1pt]  (v8) -- (v9);
            \draw[-, line width=1pt]  (v9) -- (v10);
            \draw[-, line width=1pt]  (v10) -- (v11);

            \draw[-, line width=1pt]  (u1) -- (w1);
            \draw[-, line width=1pt]  (w1) -- (v1);
            \draw[-, line width=1pt]  (u3) -- (w3);
            \draw[-, line width=1pt]  (w3) -- (v3);
            \draw[-, line width=1pt]  (u5) -- (w5);
            \draw[-, line width=1pt]  (w5) -- (v5);
            \draw[-, line width=1pt]  (u7) -- (w7);
            \draw[-, line width=1pt]  (w7) -- (v7);
            \draw[-, line width=1pt]  (u9) -- (w9);
            \draw[-, line width=1pt]  (w9) -- (v9);
            \draw[-, line width=1pt]  (u11) -- (w11);
            \draw[-, line width=1pt]  (w11) -- (v11);

            \node[draw, circle, line width=1pt, fill = white] (u) at (4,4.5) [label={above:{\scalebox{1.5}{$u$}}}]{};
            \node[draw, circle, line width=1pt, fill = white] (v) at (4,-0.5) [label={below:{\scalebox{1.5}{$v$}}}]{};
            \draw[-, line width=1pt]  (u) -- (u1);
            \draw[-, line width=1pt]  (u) -- (u5);
            \draw[-, line width=1pt]  (u) -- (u9);
            \draw[-, line width=1pt]  (v) -- (v1);
            \draw[-, line width=1pt]  (v) -- (v5);
            \draw[-, line width=1pt]  (v) -- (v9);

            \node[draw, circle, line width=1pt, fill = white,inner sep=0.6mm] (W11) at (0.45,1.7) []{};
            \node[draw, circle, line width=1pt, fill = black,inner sep=0.6mm] (W12) at (0.45,2.3) []{};
            \draw[-, line width=1pt]  (w1) -- (W11);
            \draw[-, line width=1pt]  (W11) -- (W12);
            \node[draw, circle, line width=1pt, fill = white,inner sep=0.6mm] (u21) at (0.75,2.5) []{};
            \node[draw, circle, line width=1pt, fill = black,inner sep=0.6mm] (u22) at (1.25,2.5) []{};
            \draw[-, line width=1pt]  (u2) -- (u21);
            \draw[-, line width=1pt]  (u21) -- (u22);
            \node[draw, circle, line width=1pt, fill = black,inner sep=0.6mm] (v21) at (0.75,1.5) []{};
            \node[draw, circle, line width=1pt, fill = white,inner sep=0.6mm] (v22) at (1.25,1.5) []{};
            \draw[-, line width=1pt]  (v2) -- (v22);
            \draw[-, line width=1pt]  (v22) -- (v21);
            \node[draw, circle, line width=1pt, fill = white,inner sep=0.6mm] (w31) at (2.45,1.7) []{};
            \node[draw, circle, line width=1pt, fill = black,inner sep=0.6mm] (w32) at (2.45,2.3) []{};
            \draw[-, line width=1pt]  (w3) -- (w31);
            \draw[-, line width=1pt]  (w31) -- (w32);
            \node[draw, circle, line width=1pt, fill = white,inner sep=0.6mm] (u41) at (2.75,2.5) []{};
            \node[draw, circle, line width=1pt, fill = black,inner sep=0.6mm] (u42) at (3.25,2.5) []{};
            \draw[-, line width=1pt]  (u4) -- (u41);
            \draw[-, line width=1pt]  (u41) -- (u42);
            \node[draw, circle, line width=1pt, fill = black,inner sep=0.6mm] (v41) at (2.75,1.5) []{};
            \node[draw, circle, line width=1pt, fill = white,inner sep=0.6mm] (v42) at (3.25,1.5) []{};
            \draw[-, line width=1pt]  (v4) -- (v42);
            \draw[-, line width=1pt]  (v42) -- (v41);
            \node[draw, circle, line width=1pt, fill = white,inner sep=0.6mm] (w51) at (4.45,1.7) []{};
            \node[draw, circle, line width=1pt, fill = black,inner sep=0.6mm] (w52) at (4.45,2.3) []{};
            \draw[-, line width=1pt]  (w5) -- (w51);
            \draw[-, line width=1pt]  (w51) -- (w52);
            \node[draw, circle, line width=1pt, fill = white,inner sep=0.6mm] (u61) at (4.75,2.5) []{};
            \node[draw, circle, line width=1pt, fill = black,inner sep=0.6mm] (u62) at (5.25,2.5) []{};
            \draw[-, line width=1pt]  (u6) -- (u61);
            \draw[-, line width=1pt]  (u61) -- (u62);
            \node[draw, circle, line width=1pt, fill = black,inner sep=0.6mm] (v61) at (4.75,1.5) []{};
            \node[draw, circle, line width=1pt, fill = white,inner sep=0.6mm] (v62) at (5.25,1.5) []{};
            \draw[-, line width=1pt]  (v6) -- (v62);
            \draw[-, line width=1pt]  (v62) -- (v61);
            \node[draw, circle, line width=1pt, fill = white,inner sep=0.6mm] (w71) at (6.45,1.7) []{};
            \node[draw, circle, line width=1pt, fill = black,inner sep=0.6mm] (w72) at (6.45,2.3) []{};
            \draw[-, line width=1pt]  (w7) -- (w71);
            \draw[-, line width=1pt]  (w71) -- (w72);
            \node[draw, circle, line width=1pt, fill = white,inner sep=0.6mm] (u81) at (6.75,2.5) []{};
            \node[draw, circle, line width=1pt, fill = black,inner sep=0.6mm] (u82) at (7.25,2.5) []{};
            \draw[-, line width=1pt]  (u8) -- (u81);
            \draw[-, line width=1pt]  (u81) -- (u82);
            \node[draw, circle, line width=1pt, fill = black,inner sep=0.6mm] (v81) at (6.75,1.5) []{};
            \node[draw, circle, line width=1pt, fill = white,inner sep=0.6mm] (v82) at (7.25,1.5) []{};
            \draw[-, line width=1pt]  (v8) -- (v82);
            \draw[-, line width=1pt]  (v82) -- (v81);
            \node[draw, circle, line width=1pt, fill = white,inner sep=0.6mm] (w91) at (8.45,1.7) []{};
            \node[draw, circle, line width=1pt, fill = black,inner sep=0.6mm] (w92) at (8.45,2.3) []{};
            \draw[-, line width=1pt]  (w9) -- (w91);
            \draw[-, line width=1pt]  (w91) -- (w92);
            \node[draw, circle, line width=1pt, fill = white,inner sep=0.6mm] (u101) at (8.75,2.5) []{};
            \node[draw, circle, line width=1pt, fill = black,inner sep=0.6mm] (u102) at (9.25,2.5) []{};
            \draw[-, line width=1pt]  (u10) -- (u101);
            \draw[-, line width=1pt]  (u101) -- (u102);
            \node[draw, circle, line width=1pt, fill = black,inner sep=0.6mm] (v101) at (8.75,1.5) []{};
            \node[draw, circle, line width=1pt, fill = white,inner sep=0.6mm] (v102) at (9.25,1.5) []{};
            \draw[-, line width=1pt]  (v10) -- (v102);
            \draw[-, line width=1pt]  (v102) -- (v101);
            \node[draw, circle, line width=1pt, fill = white,inner sep=0.6mm] (w111) at (10.45,1.7) []{};
            \node[draw, circle, line width=1pt, fill = black,inner sep=0.6mm] (w112) at (10.45,2.3) []{};
            \draw[-, line width=1pt]  (w11) -- (w111);
            \draw[-, line width=1pt]  (w111) -- (w112);
            
        \end{tikzpicture}
    }
\caption{A depiction of the grid structure $\mathcal{C}_{uv}$ that replaces the edge $uv\in E(G)$ in the proof of~\Cref{thm:pathwidth}, for the case where $w(uv)=3$. The vertices $u$ and $v$ are not part of $\mathcal{C}_{uv}$. The black and gray vertices have label~$1$, while the white ones have label~$0$. The vertices $u_1,u_3,u_5$ and $v_1,v_3,v_5$ represent the odd grid vertices of the first and second row, respectively. The gray vertices are those that are in the solution $S$ of \prob\ if $uv$ is directed from $u$ to $v$ in the solution of \textsc{MMO}. For legibility, we omit any pendent leaves attached to $u$ or $v$.}\label{fig:grid}
\end{figure}
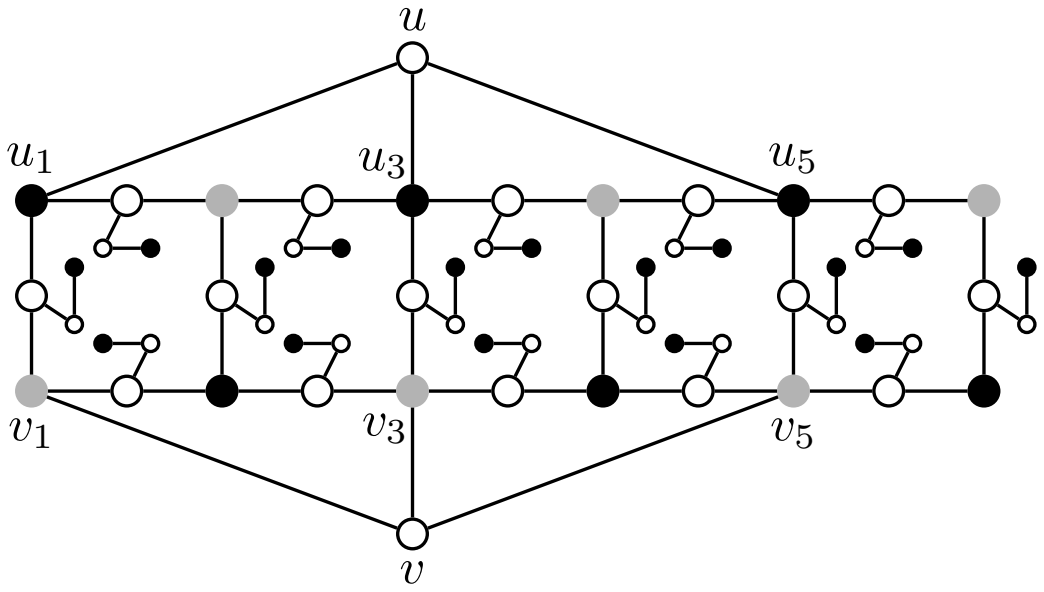
Given an instance $(G,w,R)$ of \textsc{MMO}, we construct an instance $(G',f,k)$ of \prob\ as follows. We give label~$0$ to the original vertices of $G$. For all $uv\in E(G)$, we replace the edge $uv$ by a grid structure $\mathcal{C}_{uv}$ as follows. We add a $2\times 2w(uv)$ Cartesian grid and give label~$1$ to all of its vertices. We refer to these vertices as the \emph{grid vertices} of $\mathcal{C}_{uv}$. For all $i\in \{0,\dots,w(uv)-1\}$, $u$ is adjacent to the vertex in column $2i+1$ of the first row of the grid. Symmetrically, for all $i\in \{0,\dots,w(uv)-1\}$, $v$ is adjacent to the vertex in column $2i+1$ of the second row of the grid. We say that $u$ ($v$,~resp.) is adjacent to the \emph{odd column} grid vertices of the first (second,~resp.) row of the grid. We refer to the remaining grid vertices as the \emph{even column} grid vertices of the first and second rows of the grid. Then, we subdivide all of the edges of the grid exactly once and give label~$0$ to each of these new vertices. Finally, to each of the vertices with label~$0$ in the subdivided grid, we attach a pendent path of order~$2$~(i.e.,~a~$P_2$), with the vertex of degree~$2$ having label~$0$ and the leaf having label~$1$. This completes the construction of~$\mathcal{C}_{uv}$~(see~Figure~\ref{fig:grid}). Note that we do not consider $u$ and~$v$ to be in $\mathcal{C}_{uv}$. Lastly, for all $v\in V(G)$, we possibly attach pendent leaves with label~$0$ to $v$ to ensure that $d^1_{G'}(v)-d^0_{G'}(v)=wd_G(v)-R$. Let $W$ be the sum of the edge weights in $G$ and set $k=2W$. This completes the construction of $(G',f,k)$, which is achieved in polynomial time as $w$ and $R$ are given in unary. Moreover, $0$ is the~majority label in $G'$ as each vertex with label~$1$ is in a $\mathcal{C}_{uv}$, and there are at least as many vertices with label~$0$ as those with label~$1$ in each $\mathcal{C}_{uv}$. 

For the forward direction, let $E(D)$ be an orientation of the edges of $G$, resulting in the oriented graph $D$, that is a solution to the instance $(G,w,R)$ of \textsc{MMO}. We now construct a solution $S\subseteq V(G')$ for the instance $(G',f,k)$ of \prob. For all $\overrightarrow{uv}\in E(D)$, let all $w(uv)$ vertices in $\mathcal{C}_{uv}$ that are adjacent to $v$ (i.e., the odd column grid vertices of the second row) be in $S$, and let all the $w(uv)$ even column grid vertices of the first row of $\mathcal{C}_{uv}$ be in $S$ (see Figure~\ref{fig:grid}). Note that $|S|=2W=k$. For all $uv\in E(G)$, none of the vertices in $\mathcal{C}_{uv}$ are under illusion in $G'-S$ since all of those with label~$1$ have no neighbors with label~$1$, and all of those with label~$0$ have one neighbor with label~$1$ and one neighbor with label~$0$. It remains to prove that none of the vertices of $V(G)$ are under illusion in $G'-S$. Since $E(D)$ is a solution to the instance $(G,w,R)$ of \textsc{MMO}, we have that $wd_D^-(v)\geq wd_G(v)-R$ for all $v\in V(D)$. Hence, for all $v\in V(G)$, at least $wd_G(v)-R$ neighbors of $v$ in $G'$ are in~$S$ (if $wd_G(v)-R\leq 0$, then perhaps no neighbors of $v$ in $G'$ are in $S$). As $S$ only contains vertices with label~$1$ and $d^1_{G'}(v)-d^0_{G'}(v)=wd_G(v)-R$ for all $v\in V(G)$, we have that $f$ restricted to $G'-S$ induces no illusion in $G'-S$.

For the reverse direction, let $S\subseteq V(G')$ be such that $|S|\leq 2W=k$ and $f$ restricted to $G'-S$ induces no illusion in $G'-S$. For all $uv\in E(G)$, the vertices of $\mathcal{C}_{uv}$ with label~$0$ that are adjacent to at least one of the grid vertices are all under illusion in $G'$. Hence, at least $w(uv)$ vertices must be removed from each of the two rows of the grid to eliminate the illusions for these vertices. Thus, $|S|=2W$~and~exactly $2w(uv)$ vertices of $\mathcal{C}_{uv}$ are in $S$ for all $uv\in E(G)$. Moreover, for all $uv\in E(G)$, as removing a vertex with label~$0$ from~$\mathcal{C}_{uv}$ that is under illusion in $G'$ causes its adjacent vertex with label~$0$ to become under illusion, then due to the budget, only grid vertices of $\mathcal{C}_{uv}$ are in $S$. Thus, for all $uv\in E(G)$, the vertices of $\mathcal{C}_{uv}$ that are in~$S$ are the odd column grid vertices of one of the rows and the even column grid vertices of the other row. Hence, for all $uv\in E(G)$, either all of the vertices in $\mathcal{C}_{uv}$ adjacent to $u$ are in $S$ or all those adjacent to $v$ are in $S$. To construct the oriented graph $D$ from $G$, for all $uv\in E(G)$, if all of the vertices in $\mathcal{C}_{uv}$ adjacent to $v$ ($u$, resp.) are in $S$, then $\overrightarrow{uv}\in E(D)$ ($\overrightarrow{vu}\in E(D)$, resp.). Then, for all $v\in V(D)$, we have that $wd_D^-(v)=|N_{G'}(v)\cap S|\geq wd_G(v)-R$ since $d^1_{G'}(v)-d^0_{G'}(v)=wd_G(v)-R$. Hence, for all $v\in V(D)$, $wd_D^+(v)\leq R$, and thus, $E(D)$ is a solution to the instance $(G,w,R)$ of \textsc{MMO}.

Finally, since each of the $\mathcal{C}_{uv}$'s has constant pathwidth and $\{u,v\}$ separates $\mathcal{C}_{uv}$ from the rest of $G'$, then adding the $\mathcal{C}_{uv}$'s and the pendent leaves to $G$ only increases its pathwidth by a constant, and hence, the pathwidth of $G'$ is at most a constant plus the pathwidth of $G$, and the result follows. 
\end{proof}

Despite \prob\ being intractable under some classic  structural parameterizations, we prove that it is \FPT\ parameterized by the neighborhood diversity of the input graph, a parameter that generalizes the well-studied vertex cover number. We do so by carefully exploiting the parameter to formulate the problem as an integer linear program~(ILP) with a number of variables that is a function of the neighborhood diversity of the input graph. This result combined with \Cref{thm:pathwidth} narrows down where the boundary of tractability for \prob\ lies with respect to structural parameters. 

The \emph{neighborhood diversity} of a graph $G$ is the minimum integer $p$ such that $V(G)$ can be partitioned into $V_1,\dots,V_p$, where, for all $i\in [p]$, it holds that $u,v\in V_i$ ($u\neq v$) if and only if $N_G(u)\setminus \{v\}=N_G(v)\setminus \{u\}$~\cite{La12}.

\begin{theorem}\label{thm:FPT-nd}
    \prob{} is \FPT{} parameterized by the neighborhood diversity $p$ of the input graph.
\end{theorem}
\begin{proof}
    We begin by computing the partition $V_1,\dots,V_p$ of $V(G)$ witnessing the neighborhood diversity $p$ of $G$ in $O(|V(G)|+|E(G)|)$ time~\cite{La12}. We then refine this partition by separating each of the $V_i$'s into two sets, one containing the vertices with label~$0$ and the other containing those with label~$1$. Importantly, if a $V_i$ only contains vertices with one of the two labels, then we still separate it into two sets, one of which will be the empty set. Let $\mathcal{T}=\{T_1,\dots,T_{2p}\}$ be the resulting partition. Without loss of generality, let the first $p$ sets of~$\mathcal{T}$ contain all the vertices with label~$0$, and the next $p$ sets contain those with label~$1$.  

    Given $T_i\in \mathcal{T}$, we observe two properties. First, if one vertex in~$T_i$ is under illusion, then every vertex in~$T_i$ is under illusion (as they are in the same $V_i$ and have the same~label). For the second property, let $T_{i_1},\dots,T_{i_x}$ be the sets of $\mathcal{T}$ that contain the neighbors of $T_i$. Also, assume that there exist sets $D_1\subseteq T_{i_1},\dots,D_x\subseteq T_{i_x}$ such that deleting the vertices of the $D_{\ell}$'s ($\ell\in [x]$) eliminates the illusions of the vertices in~$T_i$. Then, deleting any $|D_{\ell}|$ vertices from $T_{i_{\ell}}$ for each $\ell\in[x]$ also eliminates the illusions of the vertices in~$T_i$. Below, we formulate \prob\ in this setting as an ILP with a decision variable $x_i$ for all $i\in [2p]$, which represents the number of vertices to delete in $T_i$. Further, for all $i,j\in [2p]$, if $T_i\neq \emptyset$, then let $d_i^j:=|N(v)\cap T_j|$, where~$v$ is any vertex in $T_i$, and otherwise, set $d_i^j:=0$. That is, for any non-empty set~$T_i\in \mathcal{T}$, $d_i^j$ is the number of vertices in $T_j\in \mathcal{T}$ that are adjacent to any vertex in $T_i$. For all $i,j\in [2p]$, set $y_i^j:=0$ if $d_i^j=0$, and otherwise, set $y_i^j:=1$. Finally, we define a decision variable~$z_i$ for all $i\in [2p]$ that equals $1$ if $x_i=|T_i|$, and $0$ otherwise (constraints~(\ref{model:defz1}), (\ref{model:defz2}),~and~(\ref{model:domain})). Setting $n:=|V(G)|$, the ILP is as follows:

    \begin{flalign} 
     	   \text{Minimize} && \sum_{i \in [2p]} x_i && \nonumber \\       \text{subject to}
    &&x_i\geq |T_i|z_i &&\forall i\in[2p]\label{model:defz1}
    \\
    &&x_i\leq |T_i|-1+z_i &&\forall i\in[2p]\label{model:defz2}
    \end{flalign}
    \begin{flalign}
    nz_i+\sum_{j=1}^p (d_i^j -  x_jy_i^j) \geq \sum_{j=p+1}^{2p} (d_i^j - x_jy_i^j) & ~~\forall i\in[2p]\label{model:no-illusion}  
    \end{flalign}
    \begin{flalign}
        && z_i\in \{0,1\} \text{ and } x_i \in \mathbb{N} && \forall i\in [2p]\label{model:domain}
    \end{flalign}
    
    Constraints~(\ref{model:defz2}) and (\ref{model:domain}) ensure that at most $|T_i|$ vertices are deleted from $T_i$ for each $i\in [2p]$. 
    Let $H$ be the graph obtained by deleting any $x_i$ vertices from~$T_i$, for every $i\in[2p]$. We prove that constraint~(\ref{model:no-illusion}) is a necessary and sufficient condition for ensuring that no vertex in $H$ is under illusion. If $x_i<|T_i|$ for some $i\in [2p]$, then there exists $u\in V(H)\cap T_i$. By definition, $d_{H}^0(u)=\sum_{j=1}^p (d_i^j - x_jy_i^j)$ and $d_{H}^1(u)=\sum_{j=p+1}^{2p} (d_i^j - x_jy_i^j)$. By definition, $u$ is not under illusion in $H$ if and only if $d_{H}^0(u)\geq d_{H}^1(u)$, which is equivalent to constraint~(\ref{model:no-illusion}) when substituting in the respective equations for $d_{H}^0(u)$ and $d_{H}^1(u)$ given above since $z_i=0$ as $x_i<|T_i|$. Hence, constraint~(\ref{model:no-illusion}) is necessary and sufficient for all $i\in [2p]$ such that $x_i<|T_i|$. For all $i\in [2p]$ such that $x_i=|T_i|$, all of the vertices in $T_i$ have been deleted (and so cannot be under illusion), and constraint~(\ref{model:no-illusion}) is trivially satisfied as $z_i=1$ in this case, and thus, the left-hand side of the inequality is at least $n-1$, which is always at least the right-hand side as each vertex has at most $n-1$ neighbors.
    
    Since the ILP has $4p$ variables, we can solve it in \FPT\ time with respect to $p$~\cite{Len83}. 
\end{proof}

\section{Further Work}
In this paper, we introduced a new mechanism to eliminate illusions in a social network, and we initiated its algorithmic study. Despite establishing the problem's intractability, we managed to design efficient algorithms in particular cases, most notably including trees and graphs of bounded neighborhood diversity. Our results paint a pretty clear picture of where the boundary of tractability lies for \prob\ with respect to structural parameterizations. Specifically, it is \XNLP-hard parameterized by the pathwidth of the input graph, and \FPT\ parameterized by the neighborhood diversity of the input graph. To precisely derive the boundary of tractability for the most well-studied structural parameters, it remains to study \prob\ parameterized by, e.g., the treedepth, feedback vertex number or feedback edge number of the input graph. It would also be interesting to explore kernelization algorithms for \prob\, in particular to improve the efficiency of our \FPT\ algorithm in~\Cref{thm:FPT-nd}, and possibly develop ideas for tackling the problem when parameterized by the treedepth of the input graph. Lastly, our hardness results provide ample motivation for designing heuristics to solve \prob\ in the future. 

\section*{Acknowledgments}
This paper has received funding from the International Mobility of Researchers MSCA-F-CZ-III at CTU in Prague, $\text{CZ}.02.01.01/00/22\_010/0008601$ Programme Johannes Amos Comenius and the European Union’s Horizon Europe research and innovation actions under grant agreement No~101168560 (CoEvolution). Views and opinions expressed are however those of the author(s) only and do not necessarily reflect those of the European Union or the
Commission. Neither the European Union nor the granting
authority can be held responsible for them.

\bibliography{refs}

\end{document}